# A Re-Analysis of the WMAP Data to Determine the Detailed Characteristics of the Galactic Synchrotron Emission

**Gimhanie V. Kehelpannala[a,*], Rhodri Evans[b], and Moletlanyi Tshipa[a]**

[a] *Department of Physics, University of Botswana, 4775 Notwane Road, Gaborone, Botswana*

[b] *Department of Physics and Astronomy, Botswana International University of Science and Technology, Plot 10071, Palapye, Botswana*

*E-mail:* gimhaniek@hotmail.com, evansr@biust.ac.bw, tshipam@ub.ac.bw

We present a re-analysis of the nine WMAP maps at 23.0, 33.0, 41.0, 61.0 and 94.0 GHz (K, Ka, Q, V, and W bands respectively) to study Galactic synchrotron emission. The maps are smoothed to a common resolution of 1° FWHM (HEALPix $N_{side} = 512$) and converted to Rayleigh-Jeans brightness temperature. After subtracting the WMAP MEM free-free template, we fit each pixel with a noise-weighted least-squares model consisting of the CMB, synchrotron emission with a fixed spectral index, and thermal dust with a fixed emissivity index of 1.7. The synchrotron and dust amplitudes are constrained to be non-negative. Repeating the fit for synchrotron spectral indices between -2.5 and -3.5, we find that the Galactic plane ($|b| < 5°$) prefers $\beta \approx$ -3.0. Intermediate latitudes favour -2.7 to -3.3 without a clear minimum, and high latitudes do not constrain $\beta$. The fitted 23 GHz synchrotron amplitude is brightest in the Galactic plane, where its uncertainty and the $\chi^2$ of the fit are also largest. It correlates with the Haslam 408 MHz map extrapolated to 23 GHz in the plane (Pearson $r \approx 0.86$), but only weakly at higher latitudes. In contrast, it correlates strongly with the Planck Commander AME map at all latitudes ($r \approx$ 0.86-0.93). This suggests that anomalous microwave emission, which our model does not include, contributes to the fitted synchrotron amplitude.

[*] Speaker

# 1. Introduction

There are three main types of contamination that restrict observations of the cosmic microwave background (CMB). The contaminations there are: Galactic foregrounds, extragalactic foregrounds, and instrumental/systematic effects [1]. In this article, our focus is one of the emissions that contributes to the Galactic foreground: Synchrotron Emission.

## 1.1 Galactic Foreground Emissions

Galactic foreground emissions are the emission emitted from the Milky Way galaxy (the Galaxy) that distort the original signal from the CMB. These foreground emissions provide information regarding the physical processes in the magnetised interstellar medium and are the main obstacle in obtaining a clean full sky map of the CMB [2]. The three main Galactic foreground emissions are: free-free emission, dust emission, and synchrotron emission [3], [1]. In addition to these, there are two other emissions which have proven difficult to categorise: anomalous microwave emission (AME- spinning dust) and Galactic haze [3].

When a thermally hot electron (fast moving charged particle) interacts with an atom, molecule or ion and accelerates, it emits bremsstrahlung radiation (“braking radiation”) [4]. The bremsstrahlung is also known as *free-free emission* (or thermal bremsstrahlung) and is significant in the sky at millimetre (mm) and centimetre (cm) wavelengths (10-100 GHz frequencies) [4], [5], [6]. *Dust emission* is the thermal radiation emitted from dust grains that are found in interplanetary and interstellar space; consisting of H, C, O, Mg, Al, Si, S, Ca, Fe, and Ni elements [7], [8]. It dominates mm to infrared wavelengths ($>$ 100 GHz) [9]. *Galactic synchrotron emission* arises when cosmic ray electrons and positrons spiral around the Galactic magnetic field in a helical motion [3], [10]. While synchrotron emission exists at frequencies from several hundred MHz to several hundred GHz, it dominates at low frequencies ($\leq$ 1 GHz) [10], [11]. The emission radiated when small dust grains with nonnegligible electric dipole moments are excited into rotational modes by various methods is known as *spinning dust* (AME) [3]. While it is observed at frequencies 10 GHz - 60 GHz, it is spatially correlated with far-infrared thermal dust emission and peaks at 20 GHz- 40 GHz making it biassed towards synchrotron fits that use K and Ka bands [12],[3],[13]. However, the majority of AME excess cannot be explained by synchrotron emission and free-free [12]. The excess microwave intensity emission surrounding the Galactic centre with an uncertain origin is known as *Galactic haze* [14],[3]. There are two null hypotheses regarding the morphology and the spectrum of the haze: “the microwave haze is not synchrotron, but rather some combination of free-free and spinning dust”, and “the haze is synchrotron, but the electron spectrum required is not unusual” [15].

More information regarding synchrotron emission is given in Section 2, followed by the methodology in Section 3, results in Section 4, and analysis in Section 5.

# 2. Synchrotron Emission

When a particle of charge $q$ and mass $m$ enters a magnetic field $B$ at an angle $\theta$, its velocity $v$ can be considered as two components: a perpendicular component $(v_{\perp})$ and a parallel component $(v_{\parallel})$ to the direction of the magnetic field. The resultant velocity caused by these components results in a helical motion with a radius $r$ in the direction of the magnetic field lines at a constant speed $v_{\perp}$ with a pitch angle $\theta$. Due to the acceleration caused by the Lorentz force redirecting the trajectory of the charged particle in the magnetic field, the particle accelerates and emits power as electromagnetic radiation [16], [17], [18]. The instantaneous angular distribution of the resultant radiation depends on the velocity of the charged particle [18]. While nonrelativistic particles $(v \ll c)$ emit *cyclotron emission*, relativistic particles $(v \approx c)$ emit *synchrotron emission* [17]. When relativistic charged particles spiral around the Galactic magnetic field lines in a helical motion, they emit *Galactic synchrotron emission* [13]. According to [1], synchrotron emission arises from “electrons trapped in the magnetic fields of discrete supernova remnants and diffuse emission from cosmic-ray electrons spread throughout the Galaxy”.

The *radiated power* $P$ emitted by an electron undergoing synchrotron emission is given by $P = \frac{2q^2}{3c^3} \gamma \frac{q^2 B^2}{m_e^2 c^2} v^2 (\sin\theta)^2 = 2\sigma_T \beta^2 \gamma^2 c U_B (\sin\theta)^2$ where $m_e$ is the mass of the electron, $\sigma_T$ is the Thomson cross section $\sigma_T = \frac{8\pi}{3} \left( \frac{e^2}{m_e c^2} \right)^2$, $\beta = \frac{v}{c}$, and $U_B = \frac{B^2}{8\pi}$ is the magnetic energy density [16]. The *average synchrotron power* $\langle P \rangle$ per relativistic electron with an isotropically distributed pitch angle is given by $\langle P \rangle = 2\sigma_T \beta^2 \gamma^2 c U_B \langle (\sin\theta)^2 \rangle$ [19]. The *critical frequency* $\nu_c$ that acts as a cut-off frequency of the synchrotron emission is given by $\nu_c = \frac{3}{2} \gamma^2 \frac{qB}{2\pi m} \sin\theta$ [18].

Synchrotron emission is a *nonthermal* process, and it follows a power law instead of a Maxwellian distribution [16], [19]. The *energy distribution* of the relativistic particles (electrons) undergoing synchrotron emission with energies between $E$ and $E + dE$ is $N(E)dE = N_0 E^{-p} dE$ where $E = \gamma m c^2$ is the energy of a moving particle, $N_0$ is the number density of particles, and $p$ is the particle distribution index [17]. The *emissivity* $J_s(\nu)$ of synchrotron emission: the power emitted per unit volume per unit frequency per unit solid angle is $J_s(\nu) \approx N_0 B^{\frac{p+1}{2}} \nu^{-\frac{p-1}{2}} = N_0 B^{\frac{p+1}{2}} \nu^{-\beta}$ where $\nu$ is the frequency, $\alpha = \frac{p-1}{2}$ is the flux-density/intensity index, and $\beta = -(2 + \alpha)$ is the brightness-temperature index (spectral index) of synchrotron emission [16].

The synchrotron emission follows a *power law* $I_\nu \propto \nu^{-\beta}$ where $I_\nu$ is the specific intensity of synchrotron emission [17], [20]. According to previous investigations, the range of the spectral index $\beta$ of synchrotron emission is found to be from -2.5 to -3.3 [21], [22], [23]. Hence, synchrotron emission dominates at low frequencies and is usually negligible at higher frequencies. Since a power law in intensity stays a power law in temperature in Rayleigh-Jeans (RJ) antenna temperature units (unlike in thermal temperature units), synchrotron emission should be measured using antenna temperature, rather than thermal temperature [17].

## 3. Methodology

All nine years of data (DR5) from the Wilkinson Microwave Anisotropy Probe (WMAP) were used [24], [25]. WMAP observed the CMB using five frequency bands: K band (23.0 GHz), Ka band (33.0 GHz), Q band (41.0 GHz), V band (61.0 GHz), and W band (94.0 GHz) [1]. By default, the published data from WMAP are in thermodynamic temperatures.

As each frequency band has a different angular resolution, they were all convolved to a common angular resolution of 1° FWHM for easy comparison and were then converted to antenna temperature $T_{RJ}$ using the equation $\Delta T_{RJ} = g(x) \Delta T_{thermo}$ where $g(x) \equiv \frac{x^2 e^x}{(e^x - 1)^2}$ and $x \equiv \frac{h\nu}{kT_0}$, where $T_0 = 2.7255\ K$ is the thermodynamic temperature, $h$ is Planck’s constant, $\nu$ is the frequency, and $k$ is Boltzmann’s constant [26], before saving them as FITS files. The HEALPix $N_{side}$ is 512.

A parametric component separation method was implemented through a pixel-by-pixel noise-weighted least-squares fitting technique with non-negativity constraints on synchrotron and dust amplitudes ($A_{syn} \geq 0$ and $A_{dust} \geq 0$ respectively) to separate the four components: the CMB, synchrotron component, free-free component, and dust component (AME and haze were excluded since our objective was to investigate the large-scale synchrotron emission and not to separate every foreground and synchrotron subcomponents as well as to avoid parameter degeneracy with only five frequency bands). The WMAP MEM free-free template was used in the model instead of fitting the free-free component [24], [27]. The fixed MEM free-free template was convolved to the common angular resolution of 1° FWHM before subtracting from the observed temperature before the fitting (The HEALPix $N_{side}$ is 512). The model is:

$$T(\nu) - T_{ff}(\nu) = g(\nu)A_{CMB} + A_{syn}(\nu_0)\left(\frac{\nu}{\nu_0}\right)^{\beta_{syn}} + A_{dust}(\nu_0)\left(\frac{\nu}{\nu_0}\right)^{\beta_{dust}}$$

where $T(\nu)$ is the observed temperature at frequency $\nu$, $T_{ff}(\nu)$ is the fixed MEM free-free template, $A_{CMB}$ is the CMB amplitude in thermodynamic temperature, $g(\nu)$ is the thermodynamic to antenna temperature conversion factor, $A_{syn}$ is the synchrotron amplitude at reference frequency $\nu_0$, $A_{dust}$ is the dust amplitude at reference frequency, $\nu$ is the frequency, $\nu_0$ is the reference frequency, and $\beta$ is the spectral index (or emissivity index for the dust emission).

All five frequency bands were used for fitting, and the K band was used as our reference frequency. Hence, $A_{syn}$ is the synchrotron at 23.0 GHz. The emissivity index of the dust emission was fixed to 1.7 while we changed the spectral index of the synchrotron emission from -2.5 to -3.5.

The uncertainty map, and the $\chi^2$ at best-fit synchrotron spectral index map were mapped to determine the precision of the fitted synchrotron amplitude at each pixel, and to determine how closely the fitted model reproduces the observed WMAP temperature respectively. The reduced $\chi^2$ was compared across the synchrotron spectral indices to determine which spectral index is preferred by the WMAP data when the model reproduces WMAP data with different synchrotron spectral indices.

The spatial distribution of the fitted synchrotron emission was examined to determine whether it agrees with an independent low-frequency synchrotron tracer. The Haslam 408 GHz was used for this investigation (it was smoothed to 1° FWHM to ensure it has the same common angular resolution as the synchrotron amplitude map) [28], [29]. It was extrapolated to 23 GHz to ensure that both maps (Halam and $A_{syn}$) represent the brightness temperature at the same frequency.

Any AME contribution to, or spatial association with, the fitted synchrotron amplitude was investigated by using Planck Commander AME [30], [31] and comparing it against the synchrotron amplitude map. Only AME 1 was compared since it has the frequency closest to WMAP synchrotron amplitude; AME 1 frequency is 22.8 GHz and AME 2 frequency is 41.0 GHz [30]. No comparison against WMAP MEM was carried out since it was used in the model. The results and analysis are given in Section 4 and Section 5 respectively.

## 4. Results

The convolved emission of the CMB and the aforementioned Galactic foregrounds (in antenna temperature) at each frequency band are given in Figure 1. The maps of K band synchrotron amplitude at best-fit synchrotron spectral index, the uncertainty in K band synchrotron amplitude, the $\chi^2$ at best-fit synchrotron spectral index map, and the reduced $\chi^2$ at best-fit synchrotron spectral index map are given in Figure 2. The $\chi^2$ vs the synchrotron spectral index map is given in Figure 3. The comparison of synchrotron amplitude (synchrotron at K band) against the Haslam 408 MHz extrapolation to 23 GHz and Planck Commander AME are given in Figure 4 and Figure 5 respectively.

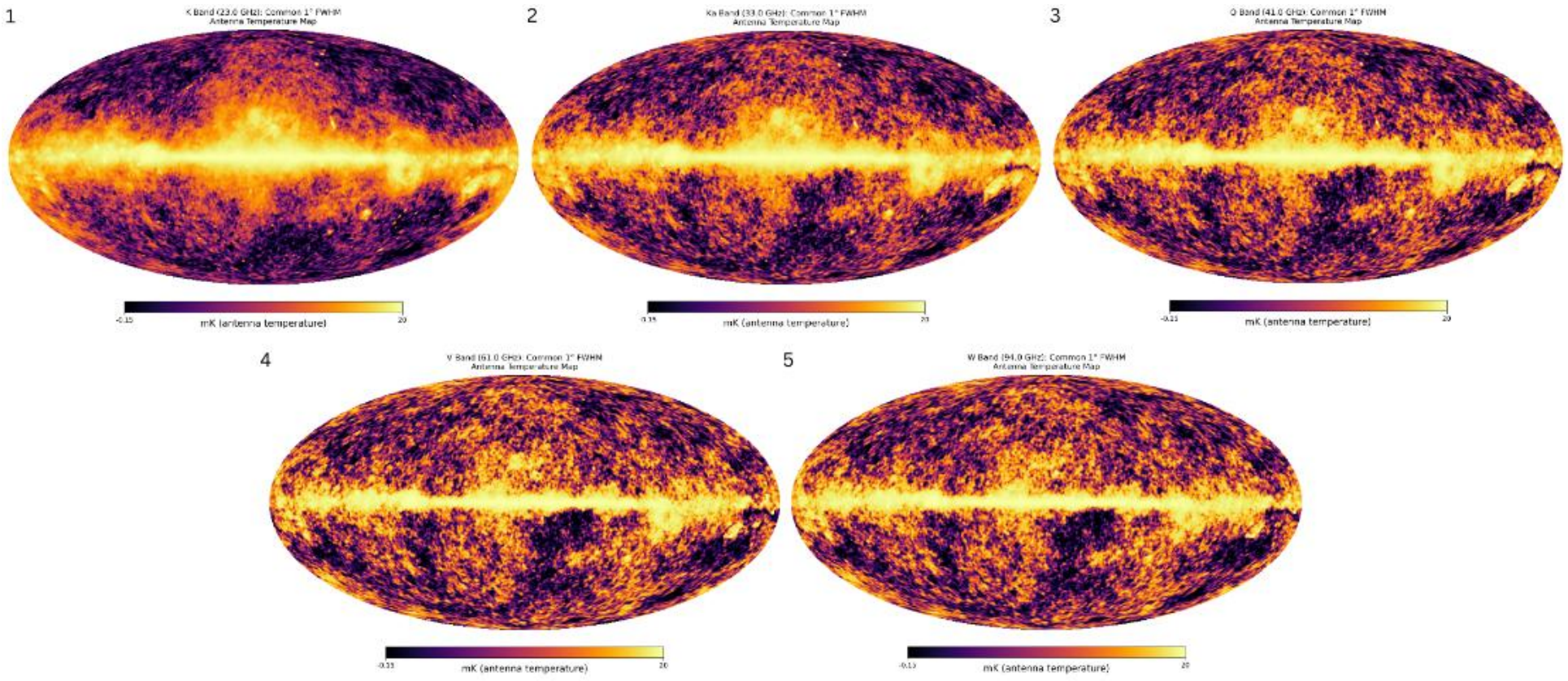

**Figure 1:** The emission from the CMB and the foregrounds in antenna temperature units at (1) K band (23.0 GHz), (2) Ka band (33.0 GHz), (3) Q band (41.0 GHz), (4) V band (61.0 GHz), and (5) W band (94.0 GHz)

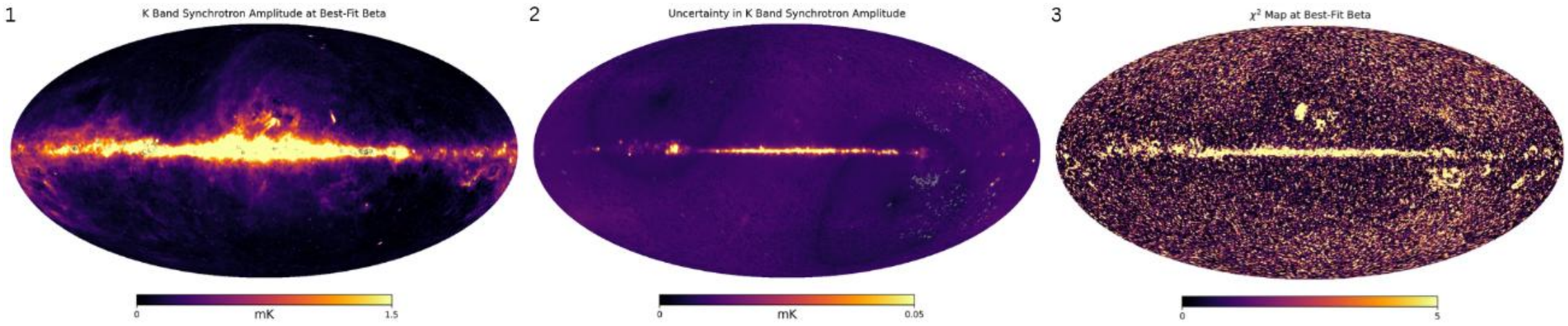

**Figure 2:** The maps of (1) K band synchrotron amplitude at best-fit synchrotron spectral index, (2) uncertainty in K band synchrotron amplitude, and (3) $\chi^2$ at best-fit synchrotron spectral index.

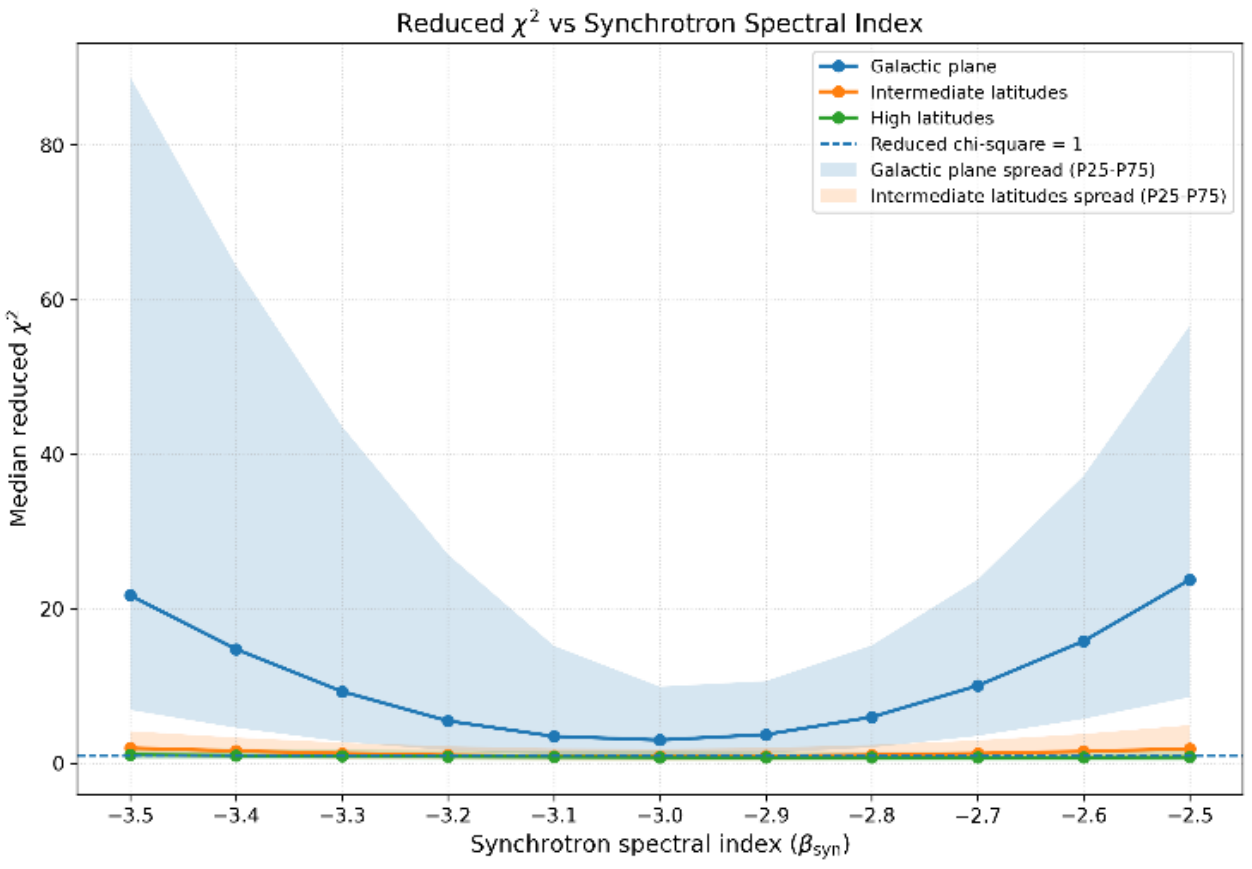

**Figure 3:** The plot of reduced $\chi^2$ vs synchrotron spectral index.

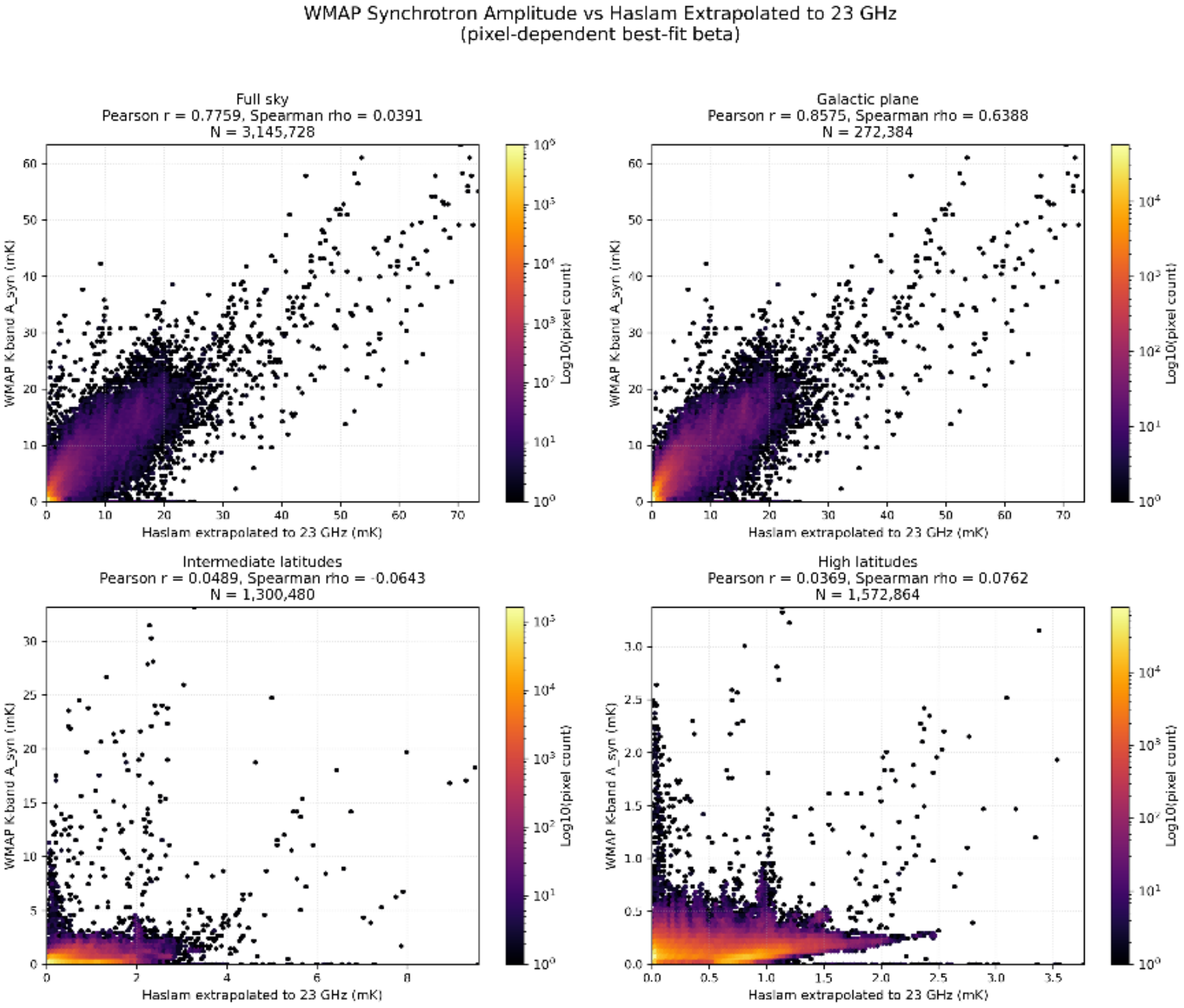

**Figure 4:** The plot of synchrotron amplitude (synchrotron at K band) vs Haslam-extrapolated to 23 GHz with best-fit synchrotron spectral index.

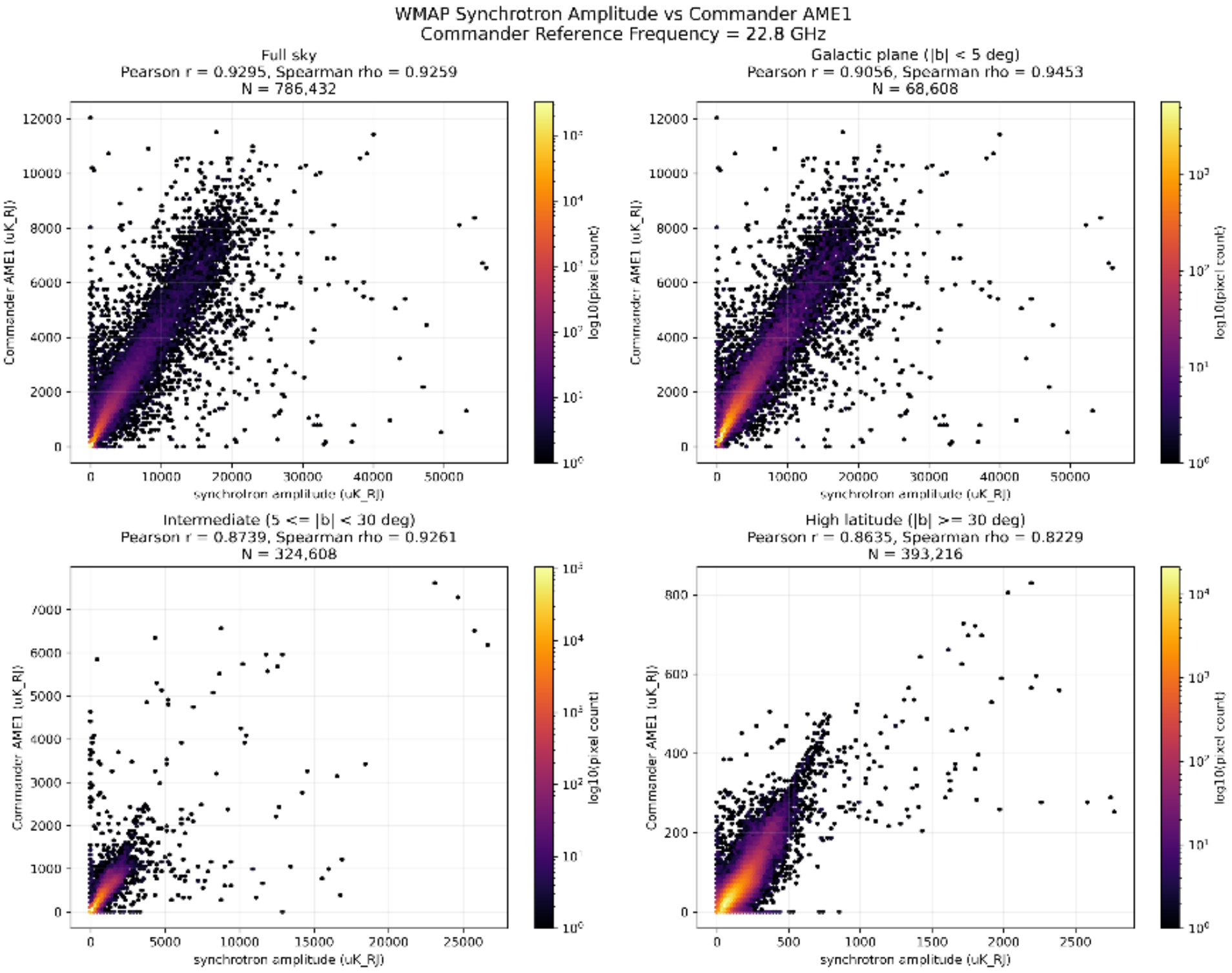

**Figure 5:** The plot of synchrotron amplitude (synchrotron at K band) vs Plank Commander AME 1.

## 5. Analysis

Figure 1 shows how different frequency bands have observed the sky at 1° resolution. As shown in Figure 1, the signals from the CMB and the foregrounds provide more details as the frequency increases. The CMB and each foreground have different strengths at each frequency band since they dominate at different frequencies. As the frequency increases the presence of dust emission increases and becomes more visible, resulting in various small scale spatial structures compared to the other components. Hence, it is important to observe the sky at different frequencies to properly analyse it.

Figure 2 (1) displays the synchrotron emission at K band, which is essentially the fitted synchrotron amplitude map that could be used to map the synchrotron at other frequency bands. Figure 2 (1) indicates that the synchrotron emission is strongest at the Galactic plane and becomes weaker at higher latitudes. Figure 2 (2) shows the uncertainty in the fitted synchrotron amplitude at K band for each sky pixel. As shown in Figure 2 (2), while the fitting has low uncertainty across the full-sky and at high Galactic latitudes, the fitting has high uncertainty at the Galactic plane. Figure 2 (3) shows how well the fitting model reproduces the WMAP temperature. As shown in Figure 2 (3), the model reproduces the WMAP temperature relatively well in most of the sky but has a large difference in the Galactic plane.

Figure 3 displays the plot of reduced $\chi^2$ vs synchrotron spectral index which determines the spectral index that is preferred by the WMAP when assuming different synchrotron spectral indices. According to Figure 3, the synchrotron spectral index preferred by the WMAP; the spectral index that gives the lowest $\chi^2$ (and provides the best-fit) in the Galactic plane is -3.00. As shown by the green line in Figure 3, at high latitudes, the fitting does not show any preference to a particular spectral index; the fitting reproduces the WMAP observations almost equally well at high latitudes. As shown by the orange line in Figure 3, at intermediate latitudes, the data favours a narrower range (-2.70 to -3.30) but with no preference to a single spectral index; the fitting reproduces the WMAP observations relatively well at intermediate latitudes.

According to Figure 4, in the Galactic plane the correlation between WMAP synchrotron amplitude and Haslam-extrapolated to 23 GHz is a strong positive correlation: $r = 0.8575$, $\rho = 0.6388$. However, at intermediate latitudes ($r = 0.9295$, $\rho = 0.9259$) and high latitudes ($r = 0.9295$, $\rho = 0.9259$) the correlation is negligible, indicating that there is no clear relationship between the WMAP synchrotron amplitude and Haslam-extrapolated emission. On the other hand, in the full-sky region, they have a positive linear relationship ($r = 0.7759$) with no overall consistent in the pixel-by-pixel rankings between WMAP synchrotron amplitudes and Haslam-extrapolated intensities ($\rho = 0.0391$). In other words, WMAP synchrotron amplitude and Haslam-extrapolated emission show similar spatial variations in the Galactic plane, but their spatial correspondence is weaker at intermediate and higher latitudes.

As shown in Figure 5, both Pearson $r$ and Spearman $\rho$ are closer to 1 at all sky regions: full-sky ($r = 0.9295$, $\rho = 0.9259$), Galactic plane ($r = 0.9056$, $\rho = 0.9453$), intermediate latitudes ($r = 0.8739$, $\rho = 0.9261$), and high latitudes ($r = 0.8635$, $\rho = 0.8229$) indicating that correlation between WMAP synchrotron amplitude and the Planck Commander AME 1 is a very strong positive correlation. Therefore, AME 1 and WMAP synchrotron amplitude show similar spatial variations. In other words, any pixels that have higher AME 1 intensity would also have higher synchrotron amplitude.

## 6. Conclusions

To conclude, synchrotron emission is strongest at the Galactic plane and becomes weaker at higher latitudes. Moreover, the fitted model has displayed its ability to separate synchrotron emission and free-free emission to vary with the Galactic latitude; at high latitudes, the fitting separates them almost well while at intermediate latitudes the fitting separates them relatively well. However, at the Galactic plane, the fitting only prefers a single synchrotron spectral index (-3.00) even though MEM free-free template was used to fix the free-free component in the fitting model. Furthermore, the correlation between WMAP synchrotron amplitude and Haslam-extrapolated emission show that they exhibit similar spatial variations in the Galactic plane, but exhibit weaker spatial correspondence at intermediate and higher latitudes while the correlation between AME 1 and WMAP synchrotron amplitude shows that they exhibit similar spatial variations.

## 7. Acknowledgments

We would like to offer our gratitude to the anonymous referee for the helpful comments and suggestions that improved this article. We would also like to thank NASA WMAP science team for making their WMAP observational data and MEM free-free template publicly available through NASA LAMBDA data archive. We would also like to offer our thanks to ESA Planck Collaboration for the publicity of the reprocessed Haslam 408 MHz and AME maps through the Planck legacy archive.